\documentclass[10pt,twoside,leqno]{article}
\usepackage[utf8]{inputenc}
\usepackage[leqno]{amsmath}
\usepackage{amsthm}
\usepackage{amsfonts,latexsym,amssymb,amscd,euscript,mathrsfs,graphicx}
\usepackage{framed}
\usepackage[letterpaper]{geometry}
\usepackage{enumitem}
\usepackage[obeyFinal,textsize=scriptsize,shadow]{todonotes}
\usepackage{tikz}

\usepackage[T1]{fontenc}

\usetikzlibrary{matrix}

\usepackage{xcolor}
\definecolor{linkblue}{RGB}{0, 70, 140}    %
\definecolor{citegreen}{RGB}{0, 110, 70}   %
\definecolor{urlred}{RGB}{150, 30, 45}     %

\usepackage{hyperref}
\hypersetup{
  colorlinks = true,     %
  linkcolor  = linkblue, %
  citecolor  = citegreen,%
  urlcolor   = urlred,   %
  filecolor  = linkblue,
}

\usepackage{cleveref}
\usepackage{soul} 
\usepackage{algorithm}
\usepackage[noend]{algpseudocode}
\newtheorem{theorem}{Theorem}
\newtheorem{lemma}{Lemma}
\newtheorem{claim}{Claim}
\newtheorem{remark}{Remark}
\usepackage{fullpage}

\newcommand{\eps}{\varepsilon}

\DeclareMathOperator*{\poly}{poly}
\newcommand{\Lap}{\text{Lap}}
\newcommand{\Exp}{\text{Exp}}

\title{\Large Optimal Bounds for Differentially Private All-Pairs Shortest Paths}
\author{
Anders Aamand\thanks{Rice University. \texttt{aa561@rice.edu}.} \and 
Rasmus Pagh\thanks{BARC, University of Copenhagen. \texttt{pagh@di.ku.dk}.} \and
Lukas Retschmeier\thanks{BARC, University of Copenhagen. \texttt{retschmeier.lukas@gmail.com}.} 
}
\date{}

\begin{document}
\maketitle
\begin{abstract}
For an $n$-vertex graph $G=(V,E,w)$, we consider the problem of privately releasing a synthetic graph $\tilde G=(V,E,\tilde w)$ under the $\ell_1$ neighboring relationship on the vector $w$ of non-negative weights, such that the shortest paths in $\tilde G$ are approximate shortest paths in $G$ within some additive error. 
This problem was introduced by Sealfon [PODS 2016] who showed that there exists an $\eps$-differentially private algorithm for the problem with error $O(n\log(n)/\eps)$ and provided a worst-case lower bound which, after a simple rescaling, implies $\Omega(n/\eps)$ expected maximum error for any $\eps$-differentially private algorithm. 
We show that the private algorithm which draws independent $Z_e\sim \Lap(1/\eps)$ for each $e\in E$ and defines  
\[\tilde w(e)=\max(1/\eps,w(e)+Z_e),\] yields a synthetic graph that, with probability $1-\exp(-\Omega(n))$, has maximum error $O(n/\eps)$, thus matching Sealfon's lower bound within constant factors.
\end{abstract}

\section{Introduction}

Computing shortest paths is one of the fundamental problems in graph algorithms. In the \emph{all-pairs shortest paths} (APSP) problem, the goal is to compute a shortest path between every pair of vertices in a weighted graph. 
We study this problem under differential privacy~\cite{dwork2006calibrating,dwork2006our}, where the graph topology is known but edge weights are private.
This models settings where sensitive information (e.g.~mobility data) determines edge weights in a graph with known vertices and edges (e.g.~due to congestion).
The objective is to release a synthetic graph such that the shortest paths in the synthetic graph are approximate shortest paths in the original graph while limiting the information revealed about the weights.

More precisely, we consider the \emph{edge-weight differential privacy} model introduced by Sealfon \cite{sealfon_shortest_2016}. 
In this model, the topology of a graph $G=(V,E,w)$ with $n$ vertices and $m$ edges is publicly known, while its non-negative edge-weight function $w\colon E\to\mathbb{R}_{\geq 0}$ is private. 
The goal is to release a private synthetic weighted graph $\tilde{G}=(V,E,\tilde{w})$ such that for all $s,t\in V$, the shortest $s$-$t$ path in $\tilde G$ is an approximately shortest $s$-$t$ path in $G$. 
We consider the $\ell_1$ neighborhood relation under which two graphs $G=(V,E,w)$ and $G'=(V,E,w')$ are neighboring if $\|w-w'\|_1\leq 1$.

Sealfon~\cite{sealfon_shortest_2016} provided an $\eps$-differentially private algorithm with additive error $O(n\log(n)/\eps)$. The algorithm adds independent Laplace noise to every edge weight and then increases all weights by $O(\log(n)/\eps)$ to ensure that they are non-negative with high probability.
Sealfon shows that the resulting synthetic graph $\tilde G$ has, with high probability, the property that any shortest path $\tilde P$ in $\tilde G$ between two nodes $s$ and $t$ is an approximate shortest $s$-$t$ path in $G$:
If $P$ is a shortest $s$-$t$ path in $G$, then $|w(\tilde P)-w(P)|=O(n\log(n)/\eps)$ with probability at least $1-n^{-\gamma}$ for any desired constant~$\gamma$. 
Sealfon also provides an $\Omega(n)$ lower bound for $\eps \leq \eps_0$ where $\eps_0 > 0$ is some absolute constant.
A simple rescaling\footnote{Given an $\eps$-DP algorithm $A$ with $\eps\le\eps_0$, let $k=\lfloor \eps_0/\eps\rfloor$ and consider the mechanism $A'(w) = A(k w)$ defined on weights $w\in\{0,1\}^E$. By group privacy $A'$ is $k\eps$-DP, where $k\eps\le\eps_0$, and since $(kw)(P)=k w(P)$ for every path $P$, its error on~$w$ is exactly $1/k$ times the error of $A$ on $kw$. Sealfon's $\Omega(n)$ bound therefore implies that $A$ has error $\Omega(kn)=\Omega(n/\eps)$ on some graph with weights in $\{0,k\}$.} shows that for arbitrary $\eps\leq\eps_0$, any $\eps$-DP algorithm with this property must incur additive error $\Omega(n/\eps)$ even if it is only required to release a single $s$-$t$ path with constant success probability. 

\subsection{Our Contribution}
In this work, we present an algorithm obtaining additive error $O(n/\eps)$ with \textit{exponentially small} error probability, thus closing the gap between the upper and lower bounds by Sealfon~\cite{sealfon_shortest_2016}. Our algorithm draws independent $Z_e\sim \Lap(1/\eps)$ from the Laplace distribution with mean $0$ and scale $1/\eps$ and sets the edge weights of the noisy graph to
\begin{equation}\label{eq:tilde-w}
    \tilde w(e)=\max(1/\eps,w(e)+Z_e) \enspace .
\end{equation}
The final synthetic graph is then $\tilde G=(V,E,\tilde w)$.
This graph is easily seen to satisfy $\varepsilon$-differential privacy:
The $\ell_1$ sensitivity of $w$ under the $\ell_1$-neighboring relation is $1$, so the vector $(w(e)+Z_e)_{e\in E}$ is private, and the final edge weights are obtained by post-processing this vector. Our main result is as follows.

\begin{theorem}\label{thm:apsp}
    Let $G=(V,E,w)$ be an undirected, simple graph with non-negative edge weights $w$. For any pair of nodes $s,t$, let $P_{s,t}$ be any shortest path between $s$ and~$t$ in $G$ and let $\tilde P_{s,t}$ be any shortest path between $s$ and~$t$ in $\tilde G = (V,E,\tilde w)$ where $\tilde w$ is defined by~\eqref{eq:tilde-w}. With probability $1-\exp(-\Omega(n))$, it holds for all $s,t\in V$ that $|w(\tilde P_{s,t})-w(P_{s,t})|=O(n/\eps)$.
\end{theorem}

Our algorithm has three benefits over the one from~\cite{sealfon_shortest_2016}: (1) it is slightly simpler, defining the noisy edge weight $\tilde w(e)=\max(1/\eps,w(e)+Z_e)$ whereas Sealfon defines $\tilde w(e)=w(e)+Z_e+C\log(n)/\eps$ for a large constant $C$, (2) it offers optimal error bounds, and (3) the error probability is $\exp(-\Omega(n))$, rather than $1/\poly(n)$. One may wonder if the even simpler algorithm which defines $\tilde w(e)=\max(0,w(e)+Z_e)$ suffices to give the same guarantee as in~\Cref{thm:apsp}. As we will discuss at the end of this paper in~\Cref{remark:cap-zero}, this approach in fact incurs error $\Omega(n\log(n)/\eps)$, at least if the algorithm can return an arbitrary shortest path in $\tilde G$.

In analyzing algorithms for privately releasing synthetic graphs which preserve all-pairs shortest paths, one can either bound the error of each edge or, more involved, union bound over all paths in the graphs using a concentration bound on the sum of the Laplace variables associated with a single path. Both of these approaches lead to error $O(n\log(n)/\eps)$ but the latter approach is of particular interest to us. Just considering a single path, standard concentration bounds imply that for any $t\geq 1$, its length (the sum of its edge-weights) is preserved within $O(tn/\eps)$ with probability $1-\exp\big(-\Omega(tn)\big)$. The additive error of $O(n\log(n)/\eps)$ comes from having to union bound over all $n^{O(n)}=\exp(O(n\log n))$ possible paths, but if it somehow sufficed to union bound over $2^{O(n)}$ sets of edges, the final error would be $O(n/\eps)$. 
Towards our main result we thus prove the following \emph{combinatorial} lemma that may be of independent interest. Below, we write $\mathcal{P}(A)=\{B:B\subseteq A\}$ for the power set of a set $A$.
\begin{lemma}\label{lemma:combinatorial}
Let $G=(V,E,w)$ be a simple graph with non-negative edge weights $w$ and $s,t$ be nodes of $G$. Denote by $d_G(s,t)$ the shortest path distance between $s$ and $t$ in $G$. There exists a family $\mathcal{F}\subseteq\mathcal{P}(E)$ of subsets of $E$, each of size at most $n-1$, such that $|\mathcal{F}|\leq 4^n$ and 
\begin{itemize}
    \item for all $S\in \mathcal{F}$, $w(S):=\sum_{e\in S}w(e)\geq d_G(s,t)$\,, and
    \item for any $s$-$t$ path $(e_1,\dots,e_k)$, there exists $S\in \mathcal{F}$ such that $S\subseteq\{e_1,\dots,e_k\}$\,.
\end{itemize}
\end{lemma}
The family $\mathcal{F}$ can be thought of as sets witnessing that the length of any $s$-$t$ path is at least $d_G(s,t)$. As long as no set in $\mathcal{F}$ decreases in weight by more than $\alpha$, no $s$-$t$ path in $\tilde G$ can have weight below $d_G(s,t)-\alpha$. Since $\mathcal{F}$ has size at most $4^n$, we can union bound over the sets in the family to obtain that we can take $\alpha=O(n/\eps)$ except with exponentially small error probability.

\Cref{lemma:combinatorial} does not quite suffice to prove~\Cref{thm:apsp}: A priori, it could be the case that a path $\tilde P=(e_1,\dots,e_k)$ with $S\subseteq \{e_1,\dots,e_k\}$ for some $S\in \mathcal{F}$ is a shortest path in the noisy graph because the edges in $R:=\{e_1,\dots,e_k\}\setminus S$ decreased in weight by $\gg n/\eps$, and so the error of the final algorithm would also be $\gg n/\eps$. 
In fact, a preliminary version of this work~\cite{aamand2025new} claimed an $O(n/\eps)$ bound for the variant of the algorithm that caps the noisy weights at zero, but the argument given there only established~\Cref{lemma:core-combinatorial}. This suffices for approximating shortest path \emph{distances} (see below), but not for the guarantee on the returned \emph{path} in~\Cref{thm:apsp}. In fact, by~\Cref{remark:cap-zero}, the cap-at-zero variant may return a path with error $\Omega(n\log(n)/\eps)$.
While working on this issue, we first identified an argument showing that $w(R)=O((n\log \log n)/\eps)$ with probability $1-1/\poly(n)$.
Using AI assistance (ChatGPT 5.6 Pro) we were able to improve this to an argument that with very high probability $w(R)=O(n/\eps)$, thus getting rid of the $O(\log \log n)$ factor.

\paragraph{Shortest path distances.} It is a natural question whether shortest path distances can be read off from the noisy graph within error $O(n/\eps)$, namely, if $|\tilde w(\tilde P_{s,t})-w(P_{s,t})|=O(n/\eps)$ with the same high probability for any $s$-$t$ shortest path $\tilde P_{s,t}$ in $\tilde G$. This is indeed the case but does not follow directly from~\Cref{thm:apsp}. For the upper bound on $\tilde w(\tilde P_{s,t})$, by the same concentration bounds as discussed above, with probability $1-\exp(-\Omega(n))$, $P_{s,t}$ has length at most $w(P_{s,t})+O(n/\eps)$ under $\tilde w$, and since $\tilde P_{s,t}$ is a shortest path in $\tilde G$, $\tilde w(\tilde P_{s,t}) \leq w(P_{s,t})+O(n/\eps)$. The lower bound follows by union bounding over the sets in $\mathcal{F}$ of~\Cref{lemma:combinatorial}: No such $S\in \mathcal{F}$ drops in weight by more than $O(n/\eps)$ with probability $1-\exp(-\Omega(n))$, and since the weights of the sets $S$ are at least $d_G(s,t)$ and since the edge set of any $s$-$t$ path contains some set $S$ as a subset, with the same high probability $\tilde w(P)\geq w(P_{s,t})-O(n/\eps)$ for \textit{any} $s$-$t$ path $P$. In particular, $\tilde w(\tilde P_{s,t})\geq w(P_{s,t})-O(n/\eps)$. Note, however, that if we just care about releasing approximate distances in $G$, much better bounds on the errors are known~\cite{chen2023differentially,fan_2022} which we discuss shortly.

\subsection{Related Work}
We suppress dependencies on the privacy parameters in the discussion of related work below.

\paragraph{Private shortest paths and distance release.}
Sealfon~\cite{sealfon_shortest_2016} introduced the private edge-weight model and studied both the release of approximate paths and the release of approximate distance values. For distance values, he obtained polylogarithmic error on trees and sublinear error on graphs with bounded edge weights. For general graphs with arbitrary weights, Chen et al.~\cite{chen2023differentially} obtained error $\widetilde{O}(n^{2/3})$ under pure differential privacy and $\widetilde{O}(\sqrt{n})$ under approximate differential privacy. Concurrently, Fan et al.~\cite{fan_2022} obtained the latter bound by releasing an augmented graph containing shortcut edges. Bodwin et al.~\cite{greg_2024} subsequently proved a $\widetilde{\Omega}(n^{1/4})$ lower bound for distance release.

The results of~\cite{chen2023differentially,fan_2022} concern the numerical distance values rather than releasing actual approximately shortest paths in the original graph. Accurate distance estimates do not automatically yield approximately shortest paths. Our objective is different: the released graph has the same public topology as $G$, and its shortest paths must be approximately shortest paths under the original weights.

\paragraph{Private minimum spanning trees.}
Beyond shortest paths, another problem which has received significant attention in Sealfon's edge-weight model~\cite{sealfon_shortest_2016} is the release of an approximate minimum spanning tree. 
McKenna, Miklau and Sheldon~\cite{McKenna_Miklau_Sheldon_2021} implicitely used a private version of Kruskal's algorithm, although formal utility guarantees where only established by Pagh, Retschmeier, Wu, and Zhang~\cite{pagh2025optimal}.
Furthermore, Pinot~\cite{pinot2018mt} also initiated the study of the $\ell_\infty$ neighboring relationship, and gave a first private version of Prim's algorithm. Later Pinot, Morvan, Yger, Gouy-Pailler, and Atif, used these results as a subroutine for a private MST-based clustering algorithm~\cite{pinot2018graph}.

Hladík and Tětek~\cite{hladik2025near} showed that a simple mechanism is near-optimal not only in the worst case but for every graph topology, and Pagh, Retschmeier, Wu, and Zhang~\cite{pagh2025optimal} showed that input perturbation---adding noise to the edge weights and running a non-private algorithm on the resulting synthetic graph, which is also the approach we take here---achieves optimal error bounds.
Recently, Imola, Pagh and Retschmeier~\cite{imola27} showed that an error of  $\Omega(n \log n)$ is indeed necessary on a worst-case topology, contrasting the problem from APSP where this present work shows that the logarithmic factor is not necessary.

\paragraph{Edge-level differential privacy.}
Another widely studied model of graph differential privacy is \emph{edge-level} privacy, where the edge set itself is private and neighboring graphs differ in a single edge~\cite{nissim2007smooth,hay2009accurate,karwa2011private}; see~\cite{raskhodnikova2016differentially} for a survey. Among many other problems, this model has been studied for cut problems~\cite{gupta2010differentially,dalirrooyfard2023nearly,chandra2026differentially,aamand2025differentially} and for releasing synthetic graphs that approximately preserve all cuts~\cite{gupta2012iterative,blocki2012johnson,arora2019differentially,eliavs2020differentially,liu2024optimal,aamand2025breaking}. Since the graph topology is private and the neighboring relation is different, results in this model are not directly comparable to ours.

\section{Algorithm for DP All-Pairs Shortest Paths}

In this section, we prove~\Cref{thm:apsp}.

\subsection{Preliminaries} For a graph $G=(V,E,w)$, and nodes $s,t\in V$, we denote by $d_G(s,t)$ the length of a shortest path between $s$ and $t$ in $G$ with weight function $w$. For a set of edges $S\subseteq E$, we denote by $w(S)$ the sum of the weights of edges in $S$. For a path $P$ we will sometimes write $w(P)$ for the sum of the weights of edges of $P$. For a set of vertices $U\subseteq V$, we will write $G[U]$ for the subgraph of $G$ induced by $U$ and $E(G[U])$ for the set of edges of $G[U]$.

We will repeatedly use the following simple tail bound on sums of exponential random variables.

\begin{lemma}[Theorem 5.1, \cite{janson2018tail}]\label{lemma:exp-sum-tail}
Let $X_1,\dots,X_n\sim \Exp(1/\eps)$ be independent exponential random variables
with mean $1/\eps$, and let $X=\sum_{i=1}^n X_i$. Then, for
$\lambda>1$,
\[
    \Pr\left[X\geq \lambda n/\eps\right]
    \leq \frac{1}{\lambda}
    e^{-n(\lambda-1-\ln\lambda)}.
\]
In particular, for $\lambda\geq 6$,
\[
    \Pr\left[X\geq \lambda n/\eps\right]
    \leq e^{-n\lambda/2}.
\]
\end{lemma}

\subsection{Shortest Path Witnesses}
We first provide the proof of the combinatorial~\Cref{lemma:combinatorial}. The following lemma is at the core of the argument.

\begin{lemma}\label{lemma:core-combinatorial}
Let $G=(V,E,w)$ be a graph with non-negative edge weights $w$, and let $s,t$ be nodes of $G$. Let $v_1,\dots, v_n$ be the vertices of $G$ sorted according to increasing shortest path distance from $s$ in $G$ (breaking ties arbitrarily except that we make the convention that $s=v_1$). Let $k$ be such that $v_k=t$.
Let $P$ be a simple path in $G$ from $s$ to $t$, and let $E_P$ be the edges of the path. Then there exists a subset $S\subseteq E_P$ such that: 
\begin{enumerate}
    \item For each $a=1,\dots, k-1$ there exists an edge $e=(v_i,v_j)\in S$ with $i\leq a$ and $j\geq a+1$.
    \item Let $e_1=(v_{i_1},v_{j_1}),\dots, e_\ell=(v_{i_\ell},v_{j_\ell})$ be the edges of $S$ with $i_a< j_a$ for $1\leq a\leq \ell$ and sorted such that $i_1<\cdots < i_\ell$. Then also $j_1<\cdots < j_\ell$.
    \item $w(S)\geq w(P_0)$ where $P_0$ is a shortest $s$-$t$ path in $G$. 
\end{enumerate}
\end{lemma}

\begin{figure}[t]
    \centering
    \includegraphics[width=\linewidth]{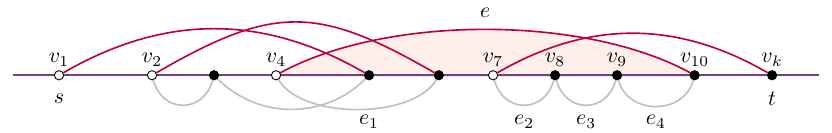}
    \caption{Vertices sorted by distance $d_G(s,v_i)$ in the graph $G$ and a path $P$ from $s$ to $t$. The red set of edges is constructed by iteratively removing edges that are covered by another edge, shown in gray. For example, the edges $e_1,e_2,e_3,e_4$ are covered by $e$. The left endpoint of each red edge is marked in white and the right endpoint in black (a vertex may be both). As we prove in~\Cref{lemma:core-combinatorial}, given the set of left endpoints and the set of right endpoints of the red edges, the set of red edges can be recovered by matching the $i$th white node from the left to the $i$th black node from the left, for $i=1,2,\dots$.}
    \label{fig:path-distances}
\end{figure}

\begin{proof}
The construction of $S$ is  visualized in \Cref{fig:path-distances}.
Let $e=(v_i,v_j)\in E$ and $e'=(v_{i'},v_{j'})\in E$ be distinct edges in $E$ with $i<j$ and $i'<j'$. We say that $e$ \emph{covers} $e'$ if $i\leq i'$ and $j\geq  j'$. We construct the set $S$ as follows: Initially, let $S$ be the edges of $P$. While $S$ contains distinct edges $e,e'$ where $e$ covers $e'$, we update $S\leftarrow S\setminus \{e'\}$. We claim that once no such update is possible, the set $S$ satisfies the three requirements of the lemma.
We discuss each in turn:
\begin{enumerate}
\item This clearly holds initially, since $P$ is an $s$-$t$ path and must at some point cross from a vertex before or including $v_a$ to a vertex after or including $v_{a+1}$. Moreover, by the requirement that a removed edge is always covered by another edge in $S$, the property is maintained after each update.
\item No two surviving edges have the same left endpoint or the same right endpoint, since otherwise one covers the other. Assume for contradiction that the claim does not hold and let $b$ be minimal such that $j_{b+1}<j_b$. Since also $i_{b}<i_{b+1}<j_{b+1}$, it follows that $e_b=(v_{i_b},v_{j_b})$ covers
$e_{b+1}=(v_{i_{b+1}},v_{j_{b+1}})$, a contradiction.
\item Let $d_i=d_G(s,v_i)$. By the triangle inequality, for $i<j$, $d_G(v_i,v_j)\geq d_j-d_i$, and in particular $w(v_i,v_j)\geq d_j-d_i$. It follows that 
\begin{align*}
w(S) =& \sum_{r=1}^{\ell} w(v_{i_r}, v_{j_r}) \geq \sum_{r=1}^\ell (d_{j_r} - d_{i_r})=\sum_{r=1}^\ell\sum_{a=i_r}^{j_r-1} (d_{a+1}-d_a) \\
\geq& \sum_{r=1}^{k-1}(d_{r+1}-d_r)=d_k-d_1=d_G(s,t)=w(P_0),
\end{align*}
where the final inequality uses the first property of the set $S$ together with the fact that $d_1\leq d_2\leq\cdots\leq d_n$.
\end{enumerate}
\end{proof}
\begin{proof}[Proof of~\Cref{lemma:combinatorial}]
Let $\mathcal{A}$ be the set of $s$-$t$ paths in $G$ and define the map $f:\mathcal{A}\to \mathcal{P}(E)$ such that for each path $P\in \mathcal{A}$, $f(P)$ is a subset of the edges of $P$ satisfying the conditions in~\Cref{lemma:core-combinatorial}. 
Define the family $\mathcal{F}=\{f(P)\mid P\in \mathcal{A}\}$. 
It follows from the second property of~\Cref{lemma:core-combinatorial}  that to specify the edges of the set $S$, it suffices to specify the left endpoints $v_{i_1},\dots,v_{i_\ell}$ and right endpoints $v_{j_1},\dots,v_{j_\ell}$ of edges in $S$ where $\ell$ is the size of $S$. 
Once this information is revealed, one can reconstruct $S=\{(v_{i_1},v_{j_1}),\dots, (v_{i_\ell},v_{j_\ell})\}$. It follows that $|\mathcal{F}|\leq 2^n\cdot 2^n=4^n$ where each factor accounts for choosing a subset of the set of nodes $V$. The third property of~\Cref{lemma:core-combinatorial} gives that $w(S)\geq d_G(s,t)$ for all $S\in \mathcal{F}$ which implies the first point of~\Cref{lemma:combinatorial}. Finally, for any $s$-$t$ path $P=(e_1,\dots,e_k)$, $S=f(P)\subseteq\{e_1,\dots,e_k\}$ and $S\in \mathcal{F}$, which implies the second point of~\Cref{lemma:combinatorial}. The proof is complete.
\end{proof}

\subsection{Proof of~\Cref{thm:apsp} }
We may assume without loss of generality that $G$ is connected. Indeed, for a pair $s,t$ in different connected components there is nothing to prove, and otherwise we apply the argument to the component containing $s$ and $t$. All bounds below only use that the relevant sets of vertices and edges have size at most $n$, so they remain valid with $n$ denoting the number of vertices of $G$ rather than of the component.

Recall that our algorithm draws $Z_e\sim \Lap(1/\eps)$ and sets the edge weights of the noisy graph to $\tilde w(e)=\max(1/\eps,w(e)+Z_e)$. 
We may assume that $\eps=1$. Indeed, for arbitrary $\eps$, we note that we can write the noisy weight of an edge as $\tilde w(e)=\frac{1}{\eps} \max(1,\eps w(e)+\eps Z_e)$. By the $\eps=1$ case and the fact that $\eps Z_e\sim \Lap(1)$, in the graph with edge weights $w'(e)=\eps w(e)$, after defining $\tilde w'(e)=\max(1,\eps w(e)+\eps Z_e)$ all shortest paths are preserved within $O(n)$.
Since rescaling the weight of all edges in a graph by $\eps$ rescales the weight of any path by $\eps$,  it follows that $\tilde G$ preserves all shortest paths of $G$ within $O(n/\eps)$. We therefore henceforth assume that $\eps=1$.

For each edge $e$, we write $Z_e=X_e-Y_e$ where $X_e,Y_e\sim \Exp(1)$ are independent and drawn from the exponential distribution with mean $1$. We further define the intermediate graph $\bar G=(V,E,\bar w)$ where $\bar w(e)=w(e)+X_e$. The final graph $\tilde G$ then has weights $\tilde w(e)=\max(1,\bar w (e)-Y_e)$.

\paragraph{Intuition behind the argument.} Before embarking on the proof, we provide a sketch of the intuition behind the argument. In the below, 'with high probability' means with probability $1-\exp(-\Omega(n))$. We will consider a process where we first add the positive noise $X_e$ to each edge weight to obtain $\bar G$ and then subtract $Y_e$ (capping at 1 if the resulting weight is below 1). It turns out that we do not really have to be concerned about the positive noise $X_e$. Essentially, it can only increase shortest path lengths, and moreover, by~\cref{lemma:exp-sum-tail}, the actual shortest path only increases by $O(n)$ with high probability. Any $O(n)$-approximate shortest path in $\bar G$ is therefore an $O(n)$ approximate shortest path in $G$. Let us for this reason forget about $\bar G$ for now and just imagine that $\tilde G$ is obtained from $G$ by defining $\tilde w(e)=\max(1,w(e)-Y_e)$. If $P$ is the shortest path between $s$ and $t$, by the same concentration bound, $P$ does not drop in weight by more than $O(n)$ with high probability. Thus, our concern is that some other path $\tilde P$ drops in weight by $\gg n$ and becomes a shortest path in $\tilde G$. For such a path $\tilde P$, we pick $S\in \mathcal{F}$ as in~\cref{lemma:combinatorial} such that $S$ is contained in the edge set of $\tilde P$. Define $R$ to be the remaining edges of $\tilde P$ not in $S$. By a union bound over the $4^n$ subsets of~\cref{lemma:combinatorial}, with high probability, subtracting the noises $Y_e$, the weight of $S$ drops by at most $O(n)$. Thus our main concern is really that $R$ drops in weight by $\gg n$ upon adding noise. To handle this, we will show that in fact $w(R)=O(n)$ with high probability, so that in particular, it can drop in weight by at most $O(n)$.

This is not so easy, but because $\tilde P$ is a shortest path in $\tilde G$, we can quickly argue that $\tilde w(R)=O(n)$ with high probability. The reason is that $\tilde P$ is a shortest path in $\tilde G$, but since $\tilde w(S)\geq w(S)-O(n)\geq d_G(s,t)-O(n)$, if $\tilde w(R)=\omega (n)$, then $\tilde w(\tilde P)\geq d_G(s,t)+\omega (n)$. Moreover, $P$ has noisy weight at most $d_G(s,t)+n$, so in particular, $\tilde P$ would not be a shortest path in $\tilde G$ after all. To argue that $w(R)=O(n)$, we introduce the notion that an edge $e\in R$ is \emph{severe} if (roughly speaking), it drops in weight by at least half its value upon adding noise. The total weight of non-severe edges in $R$ can have at most twice the weight in the initial graph as they do in the noisy graph, and hence have weight $O(n)$ under $w$ since they have weight $O(n)$ under $\tilde w$. 

For the severe edges, we again have to use that $\tilde P$ is a shortest path in $\tilde G$. Letting $V(\tilde P)$ be the nodes of $\tilde P$, we have the property that there cannot be too many edges with small weight under $w$ in the induced subgraph of $V(\tilde P)$. Namely, write $\tilde P=(v_0,\dots,v_\ell)$. Since we crucially cap at 1 when defining noisy edge weights, each edge of this path has length at least 1 under $\tilde w$. This implies that any edge connecting $v_i$ and $v_j$ has length $\geq |i-j|$ under $\tilde w$ and in particular also length $\geq |i-j|$ under $w$, at least when $|i-j|\geq 2$. It follows that for any $A\geq 1$, there can be at most $O(\ell A)=O(n A)$ edges of weight $\leq A$ in the graph induced by $V(\tilde P)$. The probability of an edge of weight $\geq A$ being severe decreases exponentially in $A$. By a careful concentration bound, one can show that for a set of edges where there are at most $O(An)$ of them of length at most $A$, the total weight of severe edges is $O(n)$ with high probability. The problem with this argument is that $\tilde P$ and hence $V(\tilde P)$ was not chosen independently of the randomness $Y_e$, in fact, $\tilde P$ was a noisy shortest path which is highly dependent on the randomness. To fix this dependence, we say that an arbitrary set of nodes $U$ is \textit{geodesic} if it has the property we used for the concentration bound that it induces at most $O(An)$ edges of weight $\leq A$ under $w$. Union bounding over all $2^n$ sets $U$, we in particular capture the set $U=V(\tilde P)$. Since the severe edges of $R$ are a subset of the edges induced by $V(\tilde P)$, we get the desired bound. 
\\ \\
Our first lemma shows that we can essentially assume that we are starting with the graph $\bar G$ and only have to consider the impact of the negative noise. It states that an approximately shortest path in $\bar G$ is also an approximately shortest path in $G$.
\begin{lemma}\label{lemma:first-positive-noise}
Let $s$ and $t$ be nodes of $G$ and $P$ a shortest $s$-$t$ path. With probability $1-\exp(-\Omega(n))$ over the randomness of $(X_e)_{e\in E}$ the following is true. If $\bar P$ is a shortest $s$-$t$ path in $\bar G$ and $\bar P_0$ is any $s$-$t$ path in $\bar G$ such that $\bar w(\bar P_0)\leq \bar w(\bar P)+O(n)$, then $w(\bar P_0)\leq w(P)+O(n)$.
\end{lemma}
\begin{proof}
Using that $P$ has at most $n-1$ edges, by~\Cref{lemma:exp-sum-tail}, with probability
$1-\exp(-\Omega(n))$,
\[
    X(P) := \sum_{e\in P} X_e = O(n).
\]
Condition on this event. Since all $X_e$ are non-negative, $w(\bar P_0) \leq \bar w(\bar P_0)$. Moreover, since $\bar P$ is a shortest path in $\bar G$, $\bar w(\bar P) \leq \bar w(P) = w(P) + X(P)$. Thus,
\[
    w(\bar P_0) \leq \bar w(\bar P_0) \leq \bar w(\bar P) + O(n) \leq w(P) + X(P) + O(n) = w(P) + O(n),
\]
as desired.
\end{proof}

Our main challenge in this section will be to prove the following lemma which states that going from $\bar G$ to $\tilde G$, with very high probability preserves shortest paths within $O(n)$ regardless of the noise added when going from $G$ to $\bar G$. 

\begin{lemma}\label{lemma:then-negative-noise}
Let $s,t\in V$ and fix $(X_e)_{e\in E}$ arbitrarily. Let $\bar P$ be a shortest $s$-$t$ path in $\bar G$. With probability $1-\exp(-\Omega(n))$ over the randomness of $(Y_e)_{e\in E}$, it holds simultaneously for any shortest $s$-$t$ path $\tilde P$ in $\tilde G$ that
\[
|\bar w(\tilde P)-\bar w(\bar P)|=O(n).
\]
\end{lemma}
Let us first show how our main result follows.
\begin{proof}[Proof of~\Cref{thm:apsp}]
It suffices to prove the result for a fixed pair $s,t\in V$ and then union bound over all $\binom{n}{2}$ pairs. Therefore, let $s,t$ be fixed, $P$ a shortest $s$-$t$ path in $G$, and $\bar P$ be a shortest $s$-$t$ path in $\bar G$. 
The conclusions of~\Cref{lemma:first-positive-noise} and~\Cref{lemma:then-negative-noise} hold simultaneously with probability $1-\exp(-\Omega(n))$.
By~\Cref{lemma:then-negative-noise}
\[
    \bar w(\tilde P)
    \leq
    \bar w(\bar P)+O(n).
\]
We may therefore apply \Cref{lemma:first-positive-noise} with
$\bar P_0=\tilde P$, obtaining $w(\tilde P) \leq w(P)+O(n)$.
On the other hand, since $P$ is a shortest $s$-$t$ path
in $G$, $w(\tilde P)\geq w(P)$. Thus, $|w(\tilde P)-w(P)|=O(n)$.
\end{proof}

\subsubsection{Proving~\Cref{lemma:then-negative-noise}}
To avoid making the rest of the proof too notationally heavy with $G$, $\bar G$, and $\tilde G$, we state a lemma that directly implies~\Cref{lemma:then-negative-noise}. 

\begin{lemma}\label{lemma:then-negative-noise2}
Let $G=(V,E,w)$ be an undirected, non-negatively weighted simple graph and $(Y_e)_{e\in E}$ be i.i.d.\ $\Exp(1)$ variables. Let $\tilde w(e)=\max(1, w (e)-Y_e)$ and $\tilde G=(V,E,\tilde w)$. Let $s,t\in V$ and let $P$ be a shortest $s$-$t$ path in $G$. With probability $1-\exp(-\Omega(n))$, for any shortest $s$-$t$ path $\tilde P$ in $\tilde G$,
\[
| w(\tilde P)- w( P)|=O(n).
\]
\end{lemma}
To obtain~\Cref{lemma:then-negative-noise}, apply~\Cref{lemma:then-negative-noise2} with $G=\bar G$, $w=\bar w$, and $P=\bar P$, and note that our algorithm returns a shortest $s$-$t$ path in $\tilde G$.
\begin{proof}
Note that $\tilde P$ is simple since every edge weight in $\tilde G$ is strictly positive.  It is clear that $w(P)\leq w(\tilde P)$ since $P$ is a shortest path in $G$. It therefore suffices to prove that $w(\tilde P)\leq w(P)+O(n)$ with probability $1-\exp(-\Omega(n))$. In other words, after adding the negative exponential noise and capping at 1, the shortest $s$-$t$ path in $\tilde G$ could not have been longer in $G$ by more than $O(n)$.

To prove this statement, we will define success events $E_1$ and $E_2$, where we can lower bound the probability of each of them by $1-\exp(-\Omega(n))$. We will then show that if $E_1$ and $E_2$ occur, then $w(\tilde P)\leq w(P)+O(n)$ which will finish the proof of the lemma. Consider the family $\mathcal{F}$ of~\Cref{lemma:combinatorial}.
Since $\tilde w(e)\geq w(e)-Y_e$ for every edge $e$, we have
\[
    \tilde w(S)\geq w(S)-\sum_{e\in S}Y_e.
\]
Every element $S\in \mathcal{F}$ has at most $n-1$ edges, since it is contained in a simple path. By~\Cref{lemma:exp-sum-tail}, and union bounding over all at most $4^n$ elements of $\mathcal{F}$, we obtain that with probability $1-\exp(-\Omega(n))$ the event below holds. 
\begin{itemize}
\item[$E_1$:] For \textit{every} $S\in \mathcal{F}$, $\tilde w(S)\geq w(S)-O(n)$.
\end{itemize} 

Now let $Q$ be the set of edges of $\tilde P$, and  let $S\in \mathcal{F}$ be such that $S\subseteq Q$. Such a set $S$ is guaranteed to exist by~\Cref{lemma:combinatorial}. Define the set of \textit{residual edges} $R=Q\setminus S$. Assuming $E_1$ holds, we obtain that
\[
w(S)\leq \tilde w(S)+O(n)\leq \tilde w(\tilde P)+O(n).
\]
Now $\tilde w(P)\leq n+w(P)$ since we only use negative noise (but cap at one). Since $\tilde P$ is a shortest $s$-$t$ path in $\tilde G$, we obtain that also $\tilde w(\tilde P)\leq n+w(P)$. We can thus continue our bound above to conclude that 
\begin{align}\label{eq:bound_on_S}
w(S)\leq w(P)+O(n).
\end{align}
This shows that we only need to be concerned with bounding $w(R)$ by $O(n)$. In fact, what we have already implies such a bound on $\tilde w(R)$:  
By~\Cref{lemma:combinatorial}, $w(P)=d_G(s,t)\leq w(S)$, so we can bound
\[
w(P)\leq w(S)\leq \tilde w(S)+O(n)= \tilde w(\tilde P)-\tilde w(R)+O(n)\leq w(P)-\tilde w(R)+O(n),
\]
which directly implies that 
\begin{align}\label{eq:bound-on-R}
    \tilde w(R)=O(n).
\end{align}

\subsection*{Bounding the weight $w(R)$ of residual edges.} 
Our next goal will be to show that also $w(R)=O(n)$ with probability $1-\exp(-\Omega(n))$. If we can do so, the proof is complete, since then by~\cref{eq:bound_on_S}
\[
w(\tilde P)= w(S)+w(R)\leq w(P)+O(n).
\]

Call an edge $e$ \textit{severe} if $w(e)\geq 10$ and $\tilde w(e)\leq w(e)/2$. By properties of the exponential distribution, the probability that an edge of weight $W\geq 10$ is severe is exactly $\exp(-W /2)$. Let $R_1=\{e\in R : e \text{ is severe}\}$ and $R_2=R\setminus R_1$ be the non-severe edges in $R$. Then, by~\Cref{eq:bound-on-R}
\[
w(R_2)\leq 2\tilde w(R_2)+10n\leq 2\tilde w(R)+10n=O(n). 
\]
It therefore suffices to bound $w(R_1)$ by $O(n)$. In order to do so, we make the following key claim.

\begin{claim}\label{claim:geodesic}
For a set of vertices $U\subseteq V$ and every positive integer $i$, define
\[
\mathcal C^{(i)}(U)
=
\left\{
e\in E(G[U]):
w(e)\in[2^i,2^{i+1})
\right\}.
\]
If $U$ is the vertex set of a shortest $s$-$t$ path $\tilde P$ in $\tilde G$, then, for every realization of the noise $(Y_e)_{e\in E}$,
\[
|\mathcal C^{(i)}(U)|
\leq 2^{i+1} n.
\]
\end{claim}

\begin{proof}
Write $\tilde P=(v_0,\ldots,v_\ell)$, so that
$U=\{v_0,\ldots,v_\ell\}$. Fix
$e=\{v_j,v_k\}\in\mathcal C^{(i)}(U)$ with $j<k$ (here we use that $G$ is undirected: the edge $e$ can be traversed from $v_j$ to $v_k$).
Since the noise is negative and $w(e)<2^{i+1}$, we have that $\tilde w(e) < 2^{i+1}$.

Every subpath of $\tilde P$ is shortest between its endpoints in $\tilde G$ (this is a standard \emph{geodesic} property of shortest paths). Since
every edge of $\tilde G$ has weight at least $1$, a shortest path between $v_j$ and $v_k$ in $\tilde G$ therefore has length at least $k-j$. It follows that $\tilde w(e)\geq k-j$, as the edge $e$ alone is a path from $v_j$ to $v_k$. In particular, we can bound the distance between the indices 
\[
k-j
\leq
\tilde w(e)
<
2^{i+1}.
\]
Thus, each edge in $\mathcal C^{(i)}(U)$ joins vertices whose positions
along $\tilde P$ differ by less than $2^{i+1}$.

For each $v_j\in U$, there are at most $2^{i+1}$ possible vertices
$v_k$ appearing after $v_j$ within this distance. Hence,
\[
|\mathcal C^{(i)}(U)|
\leq
2^{i+1}|U|.
\]
Since $|U|\leq n$, the claimed bound follows.
\end{proof}
We will say that a set $U\subseteq V$ (not necessarily being the vertices of the path $\tilde P$) is \emph{geodesic}
if $|\mathcal C^{(i)}(U)|
\leq 2^{i+1} n$ for all $i\geq 1$.
The name is motivated by \Cref{claim:geodesic}: the vertex set of any shortest path in $\tilde G$ is geodesic, for every realization of the noise.
Importantly, note that being geodesic depends only on $U$ and $G$, not on the noise added. 

We prove the following claim.

\begin{claim}\label{claim:geodesic-bound}
Let $U\subseteq V$ be geodesic, and let $A=E(G[U])$ be the edges of the graph induced by $U$. For each $e\in A$, let $I_e$ be the indicator for $e$ being severe. Then with probability $1-\exp(-10n)$, 
\[
I_U:=\sum_{e\in A}I_e w(e)=O(n).
\]
\end{claim}
\begin{proof}
Fix a geodesic set $U\subseteq V$, i.e.~$|\mathcal C^{(i)}(U)|\leq 2^{i+1} n$ for every positive integer $i$.

For every edge $e$ with $w(e)\geq 10$, we have $w(e)/2>1$, and hence $I_e=1$ if and only if $Y_e\geq \frac{w(e)}{2}$.
Thus,
\[
\Pr[I_e=1]=\exp\left(-\frac{w(e)}{2}\right).
\]
For edges with $w(e)<10$, we have $I_e=0$ by definition. Moreover, the indicators $(I_e)_{e\in A}$ are independent because each $I_e$ depends only on $Y_e$.

We proceed to bound the moment generating function of $I_U$. Using independence, we obtain
\begin{align*}
\mathbb E\left[\exp\left(\frac{I_U}{4}\right)\right]
&=
\prod_{\substack{e\in A\\w(e)\geq 10}}
\left(
1+\Pr[I_e=1]\left(e^{w(e)/4}-1\right)
\right)\leq
\exp\left(
\sum_{\substack{e\in A\\w(e)\geq 10}}
\Pr[I_e=1]e^{w(e)/4}
\right)\\
&=
\exp\left(
\sum_{\substack{e\in A\\w(e)\geq 10}}
e^{-w(e)/4}
\right).
\end{align*}
Every edge of weight at least $10$ belongs to $\mathcal C^{(i)}(U)$ for some $i\geq 3$. Therefore,
\begin{align*}
\sum_{\substack{e\in A\\w(e)\geq 10}}e^{-w(e)/4}
\leq
\sum_{i=3}^{\infty}
|\mathcal C^{(i)}(U)|e^{-2^i/4}
\leq
n\sum_{i=3}^{\infty}2^{i+1} e^{-2^i/4}
=C_0n,
\end{align*}
where $C_0$ is an absolute constant. It follows that
\[
\mathbb E\left[\exp\left(\frac{I_U}{4}\right)\right]
\leq e^{C_0n}.
\]
Thus, by Markov's inequality, for every $C>0$,
\[
\Pr[I_U\geq Cn]
\leq
e^{-Cn/4}
\mathbb E\left[\exp\left(\frac{I_U}{4}\right)\right]
\leq
\exp\left(-\left(\frac{C}{4}-C_0\right)n\right).
\]
Choosing $C\geq 4(C_0+10)$ gives
\[
\Pr[I_U\geq Cn]\leq \exp(-10n),
\]
as desired.
\end{proof}

There are at most $2^n$ geodesic subsets of $V$. Hence, by a union bound, with probability $1-\exp(-\Omega(n))$,
the conclusion of~\Cref{claim:geodesic-bound} holds simultaneously for every geodesic set $U$. In particular, it holds for the random set $U=V(\tilde P)$.
We thus define the success event $E_2$.
\begin{itemize}
    \item[$E_2$:] For all geodesic sets $U$, $I_U=O(n)$.
\end{itemize}

With this, we can complete the proof that $w(R_1)=O(n)$.
Assume that both $E_1$ and $E_2$ occur. Let $U$ be the vertex set of
$\tilde P$. By~\Cref{claim:geodesic}, $U$ is geodesic. Moreover,
$R_1\subseteq E(G[U])$, and $I_e=1$ for every $e\in R_1$. Therefore,
by $E_2$,
\[
w(R_1)
=
\sum_{e\in R_1}I_e w(e)
\leq
\sum_{e\in E(G[U])}I_e w(e)=I_U=O(n).
\]
We already showed that $w(R_2)=O(n)$, so it follows that $w(R)=O(n)$. Combining this with~\cref{eq:bound_on_S}, we obtain that 
\[
w(\tilde P)= w(R)+w(S)\leq w(P)+O(n),
\]
as desired.
\end{proof}

\begin{remark}\label{remark:cap-zero}
We briefly discuss here why the simpler approach which defines $\tilde w(e)=\max(0,w(e)+Z_e)$ still incurs error $\Omega(n\log(n)/\eps)$. 
To see this, consider the complete graph and fix a Hamiltonian path $P:s=v_1,\dots,v_n=t$ and set the weight of all edges on $P$ to zero and the weight of all edges not on $P$ to $(\log n)/(10\eps)$. 
When adding Laplace noise, the probability that an edge of weight $(\log n)/(10\eps)$ gets weight $0$ is $\frac{1}{2}n^{-1/10}$. 
Letting $E'=\{e\in E\mid \tilde w(e)=0\}$, we thus have that every edge $e$ is in $E'$ with probability at least $\frac{1}{2}n^{-1/10}$ (the probability is $1/2$ for edges on $P$). It is helpful to think of the distribution of $E'$ as almost the distribution of an Erd\H{o}s--R\'enyi graph $G(n,p)$ where $p= \frac{1}{2}n^{-1/10}$ (except that the edges $e$ on $P$ have $1/2$ probability of being in $E'$).
It is not difficult to check that $G'=(V,E')$  with high probability contains an $s$-$t$ path $\tilde P$ having $\Omega(n)$ edges and never using an edge of $P$. Indeed, let initially $U_0=V\setminus \{s,t\}$ and $u_0=s$ and construct $U_i$ and $u_i$ through the following process assuming $U_{i-1}$ and $u_{i-1}$ have already been defined: For each node $u\in U_{i-1}$ such that $(u_{i-1},u)$ is not an edge of $P$, using the principle of deferred decision, sample the edge $(u_{i-1},u)$ into $E'$ with probability $p$. If no such edge is sampled, we stop the process of constructing the $u_i,U_i$. Otherwise, we define $u_i=u$ for some $u$ where $(u_{i-1},u)$ was sampled and $U_{i}=U_{i-1}\setminus \{u_i\}$. It is easy to check that as long as $|U_{i-1}|\gg (\log n)n^{1/10}$, with high probability the process is not stopped. Moreover, once we query if an edge is sampled into $E'$, that edge is never queried again. If the process stops with $i=r$, it follows that with high probability, the sampled path $s=u_0,u_1,\dots, u_r$ has $n-O((\log n)n^{1/10})$ edges. Moreover, with the same high probability, one of the last $O((\log n)n^{1/10})$ nodes $u_{r'}$ has an edge to $t$ which is not in $P$. In particular, this gives a path $\tilde P: s=u_0,u_1,\dots, u_{r'},u_{r'+1}=t$ of length $n-O((\log n)n^{1/10})$ containing no edges of $P$ where all edge weights are 0 in $\tilde G$.
Then $\tilde P$ is an $s$-$t$ shortest path in $\tilde G$, so the algorithm might return it, but then the error is $\Omega(n\log(n)/\eps)$.
\end{remark}

\section{Discussion}

The requirement that $G$ is \emph{simple} is not critical. 
Self-loops are never part of shortest paths and can be removed, and each group of parallel edges can be replaced by a single edge whose weight is the minimum in the group. 
This map is 1-Lipschitz with respect to $\ell_1$, so running our algorithm on the resulting simple graph preserves $\varepsilon$-differential privacy.
However, the resulting output is a sequence of \emph{vertices} in an approximately shortest path, with choices among parallel edges unspecified.
An additional cost must be paid if the edges in the path must be specified, which is essentially a private selection problem whose cost depends on the number of parallel edges.

\subsection*{Acknowledgment.} 
This work was initiated while the authors were all part of BARC, supported by the VILLUM Foundation grant 54451.
Lukas Retschmeier and Rasmus Pagh were supported by a Data Science Distinguished Investigator grant from Novo Nordisk Fonden.
We are aware that another research group (which prefers to stay unnamed) has come up with a proof of~\Cref{thm:apsp} prompted by us putting forward the statement as a conjecture.
The authors would like to thank the anonymous reviewers whose comments helped improve the presentation of this work.

\subsection*{Declaration of AI use.}
As discussed in the introduction, the bound $w(R)=O(n/\eps)$ in the proof of~\Cref{lemma:then-negative-noise} was derived by ChatGPT 5.6 Pro. While working on bounding $w(R)$, we had initially identified an argument showing that $w(R)=O((n\log \log n)/\eps)$ with probability $1-1/\poly(n)$. The proof by ChatGPT was simplified by the authors who noticed that we can write the Laplace noise as a difference of exponential distributions and fix the positive noise first. We used ChatGPT and Claude Fable for proof checking and feedback on writing. 
The authors assume responsibility for all content.

\bibliographystyle{siamplain}
\bibliography{bib_checked}

@inproceedings{nissim2007smooth,
  author = {Kobbi Nissim and Sofya Raskhodnikova and Adam D. Smith},
  title = {Smooth Sensitivity and Sampling in Private Data Analysis},
  booktitle = {Proceedings of the 39th Annual {ACM} Symposium on Theory of Computing, San Diego, California, USA, June 11-13, 2007},
  year = {2007},
  doi = {10.1145/1250790.1250803},
  timestamp = {Tue, 14 Oct 2025 01:00:00 +0200},
  biburl = {https://dblp.org/rec/conf/stoc/NissimRS07.bib},
  bibsource = {dblp computer science bibliography, https://dblp.org},
  pages = {75--84},
  url = {https://doi.org/10.1145/1250790.1250803},
  _bib2doi_selected = {dblp:/rec/conf/stoc/NissimRS07.bib},
  _bib2doi_confirmed = {true},
  _bib2doi_finished = {true},
}

@article{karwa2011private,
  author = {Vishesh Karwa and Sofya Raskhodnikova and Adam D. Smith and Grigory Yaroslavtsev},
  title = {Private Analysis of Graph Structure},
  journal = {Proc. {VLDB} Endow.},
  volume = {4},
  number = {11},
  year = {2011},
  doi = {10.14778/3402707.3402749},
  timestamp = {Tue, 20 Aug 2024 01:00:00 +0200},
  biburl = {https://dblp.org/rec/journals/pvldb/KarwaRSY11.bib},
  bibsource = {dblp computer science bibliography, https://dblp.org},
  url = {http://www.vldb.org/pvldb/vol4/p1146-karwa.pdf},
  pages = {1146--1157},
  _bib2doi_selected = {dblp:/rec/journals/pvldb/KarwaRSY11.bib},
  _bib2doi_confirmed = {true},
  _bib2doi_finished = {true},
}

@inproceedings{dalirrooyfard2023nearly,
  author = {Mina Dalirrooyfard and Slobodan Mitrovic and Yuriy Nevmyvaka},
  title = {Nearly Tight Bounds for Differentially Private Multiway Cut},
  booktitle = {Advances in Neural Information Processing Systems 36: Annual Conference on Neural Information Processing Systems 2023, NeurIPS 2023, New Orleans, LA, USA, December 10 - 16, 2023},
  year = {2023},
  doi = {10.52202/075280-1084},
  timestamp = {Fri, 01 Mar 2024 00:00:00 +0100},
  biburl = {https://dblp.org/rec/conf/nips/DalirrooyfardMN23.bib},
  bibsource = {dblp computer science bibliography, https://dblp.org},
  url = {http://papers.nips.cc/paper\_files/paper/2023/hash/4e8f257e054abd24c550d55e57cec274-Abstract-Conference.html},
  _bib2doi_selected = {dblp:/rec/conf/nips/DalirrooyfardMN23.bib},
  _bib2doi_confirmed = {true},
  _bib2doi_finished = {true},
}

@inproceedings{chandra2026differentially,
  author = {Rishi Chandra and Michael Dinitz and Chenglin Fan and Zongrui Zou},
  title = {Differentially Private Algorithms for Graph Cuts: {A} Shifting Mechanism Approach and More},
  booktitle = {Proceedings of the 2026 Annual {ACM-SIAM} Symposium on Discrete Algorithms, {SODA} 2026, Vancouver, BC, Canada, January 11-14, 2026},
  year = {2026},
  doi = {10.1137/1.9781611978971.203},
  timestamp = {Thu, 19 Feb 2026 00:00:00 +0100},
  biburl = {https://dblp.org/rec/conf/soda/ChandraDFZ26.bib},
  bibsource = {dblp computer science bibliography, https://dblp.org},
  publisher = {{SIAM}},
  pages = {5688--5728},
  url = {https://doi.org/10.1137/1.9781611978971.203},
  _bib2doi_selected = {dblp:/rec/conf/soda/ChandraDFZ26.bib},
  _bib2doi_confirmed = {true},
  _bib2doi_finished = {true},
}

@inproceedings{aamand2025differentially,
  author = {Anders Aamand and Justin Y. Chen and Mina Dalirrooyfard and Slobodan Mitrovic and Yuriy Nevmyvaka and Sandeep Silwal and Yinzhan Xu},
  title = {Differentially Private Gomory-Hu Trees},
  booktitle = {Advances in Neural Information Processing Systems 38: Annual Conference on Neural Information Processing Systems 2025, NeurIPS 2025, San Diego, CA, USA, December 2-7, 2025 / Mexico City, Mexico, November 30 - December 5, 2025},
  year = {2025},
  doi = {10.52202/085713-5413},
  timestamp = {Mon, 15 Jun 2026 01:00:00 +0200},
  biburl = {https://dblp.org/rec/conf/nips/AamandCDMNSX25.bib},
  bibsource = {dblp computer science bibliography, https://dblp.org},
  url = {http://papers.nips.cc/paper\_files/paper/2025/hash/ed2fb79f2664c3d9ba878be7e575b2af-Abstract-Conference.html},
  _bib2doi_selected = {dblp:/rec/conf/nips/AamandCDMNSX25.bib},
  _bib2doi_confirmed = {true},
  _bib2doi_finished = {true},
}

@inproceedings{gupta2012iterative,
  author = {Anupam Gupta and Aaron Roth and Jonathan R. Ullman},
  title = {Iterative Constructions and Private Data Release},
  booktitle = {Theory of Cryptography - 9th Theory of Cryptography Conference, {TCC} 2012, Taormina, Sicily, Italy, March 19-21, 2012. Proceedings},
  year = {2012},
  doi = {10.1007/978-3-642-28914-9_19},
  timestamp = {Sat, 30 Sep 2023 01:00:00 +0200},
  biburl = {https://dblp.org/rec/conf/tcc/GuptaRU12.bib},
  bibsource = {dblp computer science bibliography, https://dblp.org},
  publisher = {Springer},
  volume = {7194},
  pages = {339--356},
  url = {https://doi.org/10.1007/978-3-642-28914-9\_19},
  series = {Lecture Notes in Computer Science},
  _bib2doi_selected = {dblp:/rec/conf/tcc/GuptaRU12.bib},
  _bib2doi_confirmed = {true},
  _bib2doi_finished = {true},
}

@inproceedings{arora2019differentially,
  author = {Raman Arora and Jalaj Upadhyay},
  title = {On Differentially Private Graph Sparsification and Applications},
  booktitle = {Advances in Neural Information Processing Systems 32: Annual Conference on Neural Information Processing Systems 2019, NeurIPS 2019, December 8-14, 2019, Vancouver, BC, Canada},
  year = {2019},
  url = {https://proceedings.neurips.cc/paper/2019/hash/e44e875c12109e4fa3716c05008048b2-Abstract.html},
  timestamp = {Thu, 21 Jan 2021 00:00:00 +0100},
  biburl = {https://dblp.org/rec/conf/nips/AroraU19.bib},
  bibsource = {dblp computer science bibliography, https://dblp.org},
  pages = {13378--13389},
  _bib2doi_selected = {dblp:/rec/conf/nips/AroraU19.bib},
  _bib2doi_confirmed = {true},
  _bib2doi_finished = {true},
}

@inproceedings{eliavs2020differentially,
  author = {Marek Eli{\'{a}}s and Michael Kapralov and Janardhan Kulkarni and Yin Tat Lee},
  title = {Differentially Private Release of Synthetic Graphs},
  booktitle = {Proceedings of the 2020 {ACM-SIAM} Symposium on Discrete Algorithms, {SODA} 2020, Salt Lake City, UT, USA, January 5-8, 2020},
  year = {2020},
  doi = {10.1137/1.9781611975994.34},
  timestamp = {Sun, 06 Oct 2024 01:00:00 +0200},
  biburl = {https://dblp.org/rec/conf/soda/EliasKKL20.bib},
  bibsource = {dblp computer science bibliography, https://dblp.org},
  publisher = {{SIAM}},
  pages = {560--578},
  url = {https://doi.org/10.1137/1.9781611975994.34},
  _bib2doi_selected = {dblp:/rec/conf/soda/EliasKKL20.bib},
  _bib2doi_confirmed = {true},
  _bib2doi_finished = {true},
}

@inproceedings{liu2024optimal,
  author = {Jingcheng Liu and Jalaj Upadhyay and Zongrui Zou},
  title = {Optimal Bounds on Private Graph Approximation},
  booktitle = {Proceedings of the 2024 {ACM-SIAM} Symposium on Discrete Algorithms, {SODA} 2024, Alexandria, VA, USA, January 7-10, 2024},
  year = {2024},
  doi = {10.1137/1.9781611977912.39},
  timestamp = {Thu, 05 Dec 2024 00:00:00 +0100},
  biburl = {https://dblp.org/rec/conf/soda/LiuUZ24.bib},
  bibsource = {dblp computer science bibliography, https://dblp.org},
  publisher = {{SIAM}},
  pages = {1019--1049},
  url = {https://doi.org/10.1137/1.9781611977912.39},
  _bib2doi_selected = {dblp:/rec/conf/soda/LiuUZ24.bib},
  _bib2doi_confirmed = {true},
  _bib2doi_finished = {true},
}

@inproceedings{aamand2025breaking,
  author = {Anders Aamand and Justin Y. Chen and Mina Dalirrooyfard and Slobodan Mitrovic and Yuriy Nevmyvaka and Sandeep Silwal and Yinzhan Xu},
  title = {Breaking the n1.5 Additive Error Barrier for Private and Efficient Graph Sparsification via Private Expander Decomposition},
  booktitle = {Forty-second International Conference on Machine Learning, {ICML} 2025, Vancouver, BC, Canada, July 13-19, 2025},
  year = {2025},
  url = {https://proceedings.mlr.press/v267/aamand25b.html},
  timestamp = {Wed, 04 Feb 2026 00:00:00 +0100},
  biburl = {https://dblp.org/rec/conf/icml/AamandCDMNSX25.bib},
  bibsource = {dblp computer science bibliography, https://dblp.org},
  publisher = {{PMLR} / OpenReview.net},
  volume = {267},
  series = {Proceedings of Machine Learning Research},
  _bib2doi_selected = {dblp:/rec/conf/icml/AamandCDMNSX25.bib},
  _bib2doi_confirmed = {true},
  _bib2doi_finished = {true},
}

@inproceedings{sealfon_shortest_2016,
  author = {Adam Sealfon},
  title = {Shortest Paths and Distances with Differential Privacy},
  booktitle = {Proceedings of the 35th {ACM} {SIGMOD-SIGACT-SIGAI} Symposium on Principles of Database Systems, {PODS} 2016, San Francisco, CA, USA, June 26 - July 01, 2016},
  year = {2016},
  doi = {10.1145/2902251.2902291},
  timestamp = {Thu, 19 Feb 2026 00:00:00 +0100},
  biburl = {https://dblp.org/rec/conf/pods/Sealfon16.bib},
  bibsource = {dblp computer science bibliography, https://dblp.org},
  publisher = {{ACM}},
  pages = {29--41},
  url = {https://doi.org/10.1145/2902251.2902291},
  _bib2doi_selected = {dblp:/rec/conf/pods/Sealfon16.bib},
  _bib2doi_confirmed = {true},
  _bib2doi_finished = {true},
}

@inproceedings{chen2023differentially,
  author = {Justin Y. Chen and Badih Ghazi and Ravi Kumar and Pasin Manurangsi and Shyam Narayanan and Jelani Nelson and Yinzhan Xu},
  title = {Differentially Private All-Pairs Shortest Path Distances: Improved Algorithms and Lower Bounds},
  booktitle = {Proceedings of the 2023 {ACM-SIAM} Symposium on Discrete Algorithms, {SODA} 2023, Florence, Italy, January 22-25, 2023},
  year = {2023},
  doi = {10.1137/1.9781611977554.ch184},
  timestamp = {Fri, 17 Feb 2023 00:00:00 +0100},
  biburl = {https://dblp.org/rec/conf/soda/ChenG0MNNX23.bib},
  bibsource = {dblp computer science bibliography, https://dblp.org},
  publisher = {{SIAM}},
  pages = {5040--5067},
  url = {https://doi.org/10.1137/1.9781611977554.ch184},
  _bib2doi_selected = {dblp:/rec/conf/soda/ChenG0MNNX23.bib},
  _bib2doi_confirmed = {true},
  _bib2doi_finished = {true},
}

@inproceedings{fan_2022,
  author = {Chenglin Fan and Ping Li and Xiaoyun Li},
  title = {Private Graph All-Pairwise-Shortest-Path Distance Release with Improved Error Rate},
  booktitle = {Advances in Neural Information Processing Systems 35: Annual Conference on Neural Information Processing Systems 2022, NeurIPS 2022, New Orleans, LA, USA, November 28 - December 9, 2022},
  year = {2022},
  doi = {10.52202/068431-1297},
  timestamp = {Mon, 08 Jan 2024 00:00:00 +0100},
  biburl = {https://dblp.org/rec/conf/nips/Fan0L22.bib},
  bibsource = {dblp computer science bibliography, https://dblp.org},
  url = {http://papers.nips.cc/paper\_files/paper/2022/hash/71b17f00017da0d73823ccf7fbce2d4f-Abstract-Conference.html},
  _bib2doi_selected = {dblp:/rec/conf/nips/Fan0L22.bib},
  _bib2doi_confirmed = {true},
  _bib2doi_finished = {true},
}

@inproceedings{greg_2024,
  author = {Greg Bodwin and Chengyuan Deng and Jie Gao and Gary Hoppenworth and Jalaj Upadhyay and Chen Wang},
  title = {The Discrepancy of Shortest Paths},
  booktitle = {51st International Colloquium on Automata, Languages, and Programming, {ICALP} 2024, Tallinn, Estonia, July 8-12, 2024},
  year = {2024},
  doi = {10.4230/LIPIcs.ICALP.2024.27},
  timestamp = {Wed, 25 Feb 2026 00:00:00 +0100},
  biburl = {https://dblp.org/rec/conf/icalp/BodwinD0HU024.bib},
  bibsource = {dblp computer science bibliography, https://dblp.org},
  publisher = {Schloss Dagstuhl - Leibniz-Zentrum f{\"{u}}r Informatik},
  volume = {297},
  pages = {27:1--27:20},
  url = {https://doi.org/10.4230/LIPIcs.ICALP.2024.27},
  series = {LIPIcs},
  _bib2doi_selected = {dblp:/rec/conf/icalp/BodwinD0HU024.bib},
  _bib2doi_confirmed = {true},
  _bib2doi_finished = {true},
}

@inproceedings{gupta2010differentially,
  author = {Anupam Gupta and Katrina Ligett and Frank McSherry and Aaron Roth and Kunal Talwar},
  title = {Differentially Private Combinatorial Optimization},
  booktitle = {Proceedings of the Twenty-First Annual {ACM-SIAM} Symposium on Discrete Algorithms, {SODA} 2010, Austin, Texas, USA, January 17-19, 2010},
  year = {2010},
  doi = {10.1137/1.9781611973075.90},
  timestamp = {Sat, 30 Sep 2023 01:00:00 +0200},
  biburl = {https://dblp.org/rec/conf/soda/GuptaLMRT10.bib},
  bibsource = {dblp computer science bibliography, https://dblp.org},
  publisher = {{SIAM}},
  pages = {1106--1125},
  url = {https://doi.org/10.1137/1.9781611973075.90},
  _bib2doi_selected = {dblp:/rec/conf/soda/GuptaLMRT10.bib},
  _bib2doi_confirmed = {true},
  _bib2doi_finished = {true},
}

@article{janson2018tail,
  author = {Janson, Svante},
  title = {Tail Bounds for Sums of Geometric and Exponential Variables},
  journal = {Statistics \& Probability Letters},
  volume = {135},
  year = {2018},
  doi = {10.1016/j.spl.2017.11.017},
  _bib2doi_finished = {true},
}

@inproceedings{dwork2006calibrating,
  author = {Cynthia Dwork and Frank McSherry and Kobbi Nissim and Adam D. Smith},
  title = {Calibrating Noise to Sensitivity in Private Data Analysis},
  booktitle = {Theory of Cryptography, Third Theory of Cryptography Conference, {TCC} 2006, New York, NY, USA, March 4-7, 2006, Proceedings},
  year = {2006},
  doi = {10.1007/11681878_14},
  timestamp = {Tue, 14 Oct 2025 01:00:00 +0200},
  biburl = {https://dblp.org/rec/conf/tcc/DworkMNS06.bib},
  bibsource = {dblp computer science bibliography, https://dblp.org},
  publisher = {Springer},
  volume = {3876},
  pages = {265--284},
  url = {https://doi.org/10.1007/11681878\_14},
  series = {Lecture Notes in Computer Science},
  _bib2doi_selected = {dblp:/rec/conf/tcc/DworkMNS06.bib},
  _bib2doi_confirmed = {true},
  _bib2doi_finished = {true},
}

@inproceedings{dwork2006our,
  author = {Cynthia Dwork and Krishnaram Kenthapadi and Frank McSherry and Ilya Mironov and Moni Naor},
  title = {Our Data, Ourselves: Privacy Via Distributed Noise Generation},
  booktitle = {Advances in Cryptology - {EUROCRYPT} 2006, 25th Annual International Conference on the Theory and Applications of Cryptographic Techniques, St. Petersburg, Russia, May 28 - June 1, 2006, Proceedings},
  year = {2006},
  doi = {10.1007/11761679_29},
  timestamp = {Fri, 02 Nov 2018 00:00:00 +0100},
  biburl = {https://dblp.org/rec/conf/eurocrypt/DworkKMMN06.bib},
  bibsource = {dblp computer science bibliography, https://dblp.org},
  publisher = {Springer},
  volume = {4004},
  pages = {486--503},
  url = {https://doi.org/10.1007/11761679\_29},
  series = {Lecture Notes in Computer Science},
  _bib2doi_selected = {dblp:/rec/conf/eurocrypt/DworkKMMN06.bib},
  _bib2doi_confirmed = {true},
  _bib2doi_finished = {true},
}

@inproceedings{blocki2012johnson,
  author = {Jeremiah Blocki and Avrim Blum and Anupam Datta and Or Sheffet},
  title = {The Johnson-Lindenstrauss Transform Itself Preserves Differential Privacy},
  booktitle = {53rd Annual {IEEE} Symposium on Foundations of Computer Science, {FOCS} 2012, New Brunswick, NJ, USA, October 20-23, 2012},
  year = {2012},
  doi = {10.1109/FOCS.2012.67},
  timestamp = {Sun, 04 Jan 2026 00:00:00 +0100},
  biburl = {https://dblp.org/rec/conf/focs/BlockiBDS12.bib},
  bibsource = {dblp computer science bibliography, https://dblp.org},
  publisher = {{IEEE} Computer Society},
  pages = {410--419},
  url = {https://doi.org/10.1109/FOCS.2012.67},
  _bib2doi_selected = {dblp:/rec/conf/focs/BlockiBDS12.bib},
  _bib2doi_confirmed = {true},
  _bib2doi_finished = {true},
}

@inproceedings{pinot2018graph,
  author = {Rafael Pinot and Anne Morvan and Florian Yger and C{\'{e}}dric Gouy{-}Pailler and Jamal Atif},
  title = {Graph-based Clustering under Differential Privacy},
  booktitle = {Proceedings of the Thirty-Fourth Conference on Uncertainty in Artificial Intelligence, {UAI} 2018, Monterey, California, USA, August 6-10, 2018},
  year = {2018},
  url = {http://auai.org/uai2018/proceedings/papers/132.pdf},
  timestamp = {Wed, 09 Mar 2022 00:00:00 +0100},
  biburl = {https://dblp.org/rec/conf/uai/PinotMYGA18.bib},
  bibsource = {dblp computer science bibliography, https://dblp.org},
  publisher = {{AUAI} Press},
  pages = {329--338},
  _bib2doi_selected = {dblp:/rec/conf/uai/PinotMYGA18.bib},
  _bib2doi_confirmed = {true},
  _bib2doi_finished = {true},
}

@inproceedings{hladik2025near,
  author = {Richard Hlad{\'{\i}}k and Jakub Tetek},
  title = {Near-Universally-Optimal Differentially Private Minimum Spanning Trees},
  booktitle = {6th Symposium on Foundations of Responsible Computing, {FORC} 2025, Stanford University, CA, USA, June 4-6, 2025},
  year = {2025},
  doi = {10.4230/LIPIcs.FORC.2025.6},
  timestamp = {Tue, 03 Jun 2025 01:00:00 +0200},
  biburl = {https://dblp.org/rec/conf/forc/HladikT25a.bib},
  bibsource = {dblp computer science bibliography, https://dblp.org},
  publisher = {Schloss Dagstuhl - Leibniz-Zentrum f{\"{u}}r Informatik},
  volume = {329},
  pages = {6:1--6:19},
  url = {https://doi.org/10.4230/LIPIcs.FORC.2025.6},
  series = {LIPIcs},
  _bib2doi_selected = {dblp:/rec/conf/forc/HladikT25a.bib},
  _bib2doi_confirmed = {true},
  _bib2doi_finished = {true},
}

@article{pagh2025optimal,
  author = {Rasmus Pagh and Lukas Retschmeier and Hao Wu and Hanwen Zhang},
  title = {Optimal Bounds for Private Minimum Spanning Trees via Input Perturbation},
  booktitle = {Proceedings of the Symposium on Principles of Database Systems (PODS)},
  year = {2025},
  doi = {10.1145/3725240},
  timestamp = {Sat, 09 Aug 2025 01:00:00 +0200},
  biburl = {https://dblp.org/rec/journals/pacmmod/PaghRWZ25.bib},
  bibsource = {dblp computer science bibliography, https://dblp.org},
  journal = {Proc. {ACM} Manag. Data},
  number = {2},
  volume = {3},
  pages = {103:1--103:26},
  url = {https://doi.org/10.1145/3725240},
  _bib2doi_selected = {dblp:/rec/journals/pacmmod/PaghRWZ25.bib},
  _bib2doi_confirmed = {true},
  _bib2doi_finished = {true},
}

@inproceedings{aamand2025new,
  author = {Aamand, Anders and Pagh, Rasmus and Retschmeier, Lukas},
  title = {New Bounds for Private Graph Optimization Problems via Synthetic Graphs},
  booktitle = {Theory and Practice of Differential Privacy (TPDP)},
  year = {2025},
  note = {Workshop abstract},
  url = {https://tpdp.journalprivacyconfidentiality.org/2025/pdf/aamand.pdf},
  _bib2doi_finished = {true},
}

@inproceedings{hay2009accurate,
  author = {Michael Hay and Chao Li and Gerome Miklau and David D. Jensen},
  title = {Accurate Estimation of the Degree Distribution of Private Networks},
  booktitle = {{ICDM} 2009, The Ninth {IEEE} International Conference on Data Mining, Miami, Florida, USA, 6-9 December 2009},
  year = {2009},
  doi = {10.1109/ICDM.2009.11},
  timestamp = {Fri, 24 Mar 2023 00:00:00 +0100},
  biburl = {https://dblp.org/rec/conf/icdm/HayLMJ09.bib},
  bibsource = {dblp computer science bibliography, https://dblp.org},
  publisher = {{IEEE} Computer Society},
  pages = {169--178},
  url = {https://doi.org/10.1109/ICDM.2009.11},
  _bib2doi_selected = {dblp:/rec/conf/icdm/HayLMJ09.bib},
  _bib2doi_confirmed = {true},
  _bib2doi_finished = {true},
}

@incollection{raskhodnikova2016differentially,
  author = {Sofya Raskhodnikova and Adam D. Smith},
  title = {Differentially Private Analysis of Graphs},
  booktitle = {Encyclopedia of Algorithms},
  year = {2016},
  doi = {10.1007/978-1-4939-2864-4_549},
  timestamp = {Tue, 20 Aug 2024 01:00:00 +0200},
  biburl = {https://dblp.org/rec/reference/algo/RaskhodnikovaS16.bib},
  bibsource = {dblp computer science bibliography, https://dblp.org},
  pages = {543--547},
  url = {https://doi.org/10.1007/978-1-4939-2864-4\_549},
  _bib2doi_selected = {dblp:/rec/reference/algo/RaskhodnikovaS16.bib},
  _bib2doi_confirmed = {true},
  _bib2doi_finished = {true},
}

@inproceedings{imola27,
  author = {Imola, Jacob and Pagh, Rasmus and Retschmeier, Lukas},
  title = {Lower Bounds for Private Graph Optimization Problems using Reconstruction Attacks},
  booktitle = {Proceedings of the Symposium on Principles of Database Systems (PODS)},
  year = {2027},
  timestamp = {Tue, 06 Oct 2026 01:00:00 +0200},
  biburl = {https://dblp.org/rec/journals/corr/abs-2609-10877.bib},
  bibsource = {dblp computer science bibliography, https://dblp.org},
  doi = {10.48550/arXiv.2609.10877},
  _bib2doi_selected = {dblp:/rec/journals/corr/abs-2609-10877.bib},
  _bib2doi_confirmed = {true},
  _bib2doi_finished = {true},
}

@article{McKenna_Miklau_Sheldon_2021,
  title = {Winning the {NIST} Contest: {A} scalable and general approach to differentially private synthetic data},
  volume = {11},
  url = {https://doi.org/10.29012/jpc.778},
  doi = {10.29012/jpc.778},
  number = {3},
  journal = {J. Priv. Confidentiality},
  author = {Ryan McKenna and Gerome Miklau and Daniel Sheldon},
  year = {2021},
  month = {Dec.},
  timestamp = {Mon, 28 Aug 2023 01:00:00 +0200},
  biburl = {https://dblp.org/rec/journals/jpc/McKennaMS21.bib},
  bibsource = {dblp computer science bibliography, https://dblp.org},
  _bib2doi_selected = {dblp:/rec/journals/jpc/McKennaMS21.bib},
  _bib2doi_confirmed = {true},
  _bib2doi_finished = {true},
}

@article{pinot2018mt,
  author = {Rafael Pinot},
  year = {2018},
  month = {01},
  title = {Minimum spanning tree release under differential privacy constraints},
  doi = {10.48550/arXiv.1801.06423},
  timestamp = {Thu, 01 Oct 2026 01:00:00 +0200},
  biburl = {https://dblp.org/rec/journals/corr/abs-1801-06423.bib},
  bibsource = {dblp computer science bibliography, https://dblp.org},
  journal = {CoRR},
  volume = {abs/1801.06423},
  url = {https://doi.org/10.48550/arXiv.1801.06423},
  eprinttype = {arXiv},
  eprint = {1801.06423},
  _bib2doi_selected = {dblp:/rec/journals/corr/abs-1801-06423.bib},
  _bib2doi_confirmed = {true},
  _bib2doi_finished = {true},
}
\end{document}